# Shortest-Path Topology versus Constrained-Fluctuation Extreme-Value Statistics in the Rupture of Phantom Polymer Networks

Yuichi Masubuchi*

Department of Materials Physics, Nagoya University, Nagoya 464-8603, Japan

E-mail: mas@mp.pse.nagoya-u.ac.jp

## Abstract

For polymer networks, two microscopic theories have recently been proposed to explain the topological origin of rupture stretch. The spatial-branching shortest-path theory of Zhang et al. relates rupture to the shortest topological path governed by the branching factor $\mu$. The constrained-fluctuation extreme-value theory of Masubuchi and Everaers attributes first bond scission to the extreme tail of ground-state strand extensions $w_0$. In this study, both theories are evaluated on nearly 40,000 realizations of athermal phantom star-polymer networks spanning uniform functionality, conversion, mixing ratio of different functionalities, strand length, polymer density, and system size. Without fitting rupture data, the measured shortest periodic path scale $\lambda_{\mathrm{SP}}$ is found to follow Zhang’s spatial-branching scaling with finite-size deviations and to correlate strongly with the nominal stress peak $\lambda_b$. However, the simulations also reveal that uniform tautening of the initial shortest periodic paths is not required for first scission in the present networks. Nevertheless, concerning the established cycle rank $\xi$ dependence of $\lambda_b$, the approximate uniform-network mapping $\mu \approx 1 + 2\xi$ converts the shortest-path scale $\lambda_{\mathrm{SP}}(\mu)$ into a proxy for $\lambda_b(\xi)$ as $\lambda_b(\xi) = C_{\mathrm{SP}}/\sqrt{\ln(1 + 2\xi)}$, with a single fitting parameter $C_{SP}$. This functional form realizes prediction accuracy similar to the constrained-fluctuation theory $\lambda_b(\xi) = C_{\mathrm{EV}}\sqrt{(1 + \xi)/\xi}$, with one fitted coefficient $C_{EV}$. Neither one-coefficient expression, calibrated at a fixed density, captures the full density series. Instead, this dependence is represented empirically by the parameters of the mechanical series model by Masubuchi et al. written as $\lambda_b(\xi) = (\lambda_{bs} - 1)[1 + \nu_h/(1 + 2\xi)] + 1$, where $\lambda_{bs}$ and $\nu_h$ are fitted.

## 1. Introduction

The microscopic origin of rupture in cross-linked polymer networks has been studied extensively. However, the topological origin of failure stretch remains debated.[1–4] One of the oldest and most influential microscopic pictures attributes network fracture to the shortest (minimal) topological paths spanning the system. In pioneering coarse-grained molecular dynamics simulations of cross-linked polymer adhesive layers, Stevens[5,6] demonstrated that the macroscopic failure strain is closely related to the extension required to pull minimal spanning paths taut. These taut paths concentrate load and initiate sequential bond scission. This shortest-path concept has been formalized and extended. For instance, Zhang et al.[7] modeled randomly cross-linked networks as spatial branching random walks characterized by a mean branching factor $\mu$ and Gaussian strand increments. According to their theory, the shortest topological path advances at an asymptotic speed $v_{\mathrm{SP}} \propto l_K\sqrt{N_K \ln \mu}$, where $l_K$ and $N_K$ are the length and number of Kuhn segments on each network strand. This path speed yields a characteristic uniform-taut stretch $\lambda_{\mathrm{SP}} \propto \sqrt{N_K/\ln \mu}$. Mohanty et al.[8] related sequential scission and the stress peak to the short-length tail of a distribution of shortest paths between distant nodes. Yu and Jackson[9] performed atomistic simulations and found that first scission in thermoset networks is most likely on the shortest path and that its onset correlates with path length. Li et al.[10] also related scission onset in unentangled elastomers to shortest-path straightening. They treated single-chain rupture through a force-dependent activation barrier. A path-population theory has also been proposed to distinguish first scission from peak strength[11]. On the experimental side, force-responsive mechanophore probes embedded in elastomers and gels have enabled direct optical detection of covalent bond scission well before macroscopic failure. These observations suggest breakage along shortest load-bearing paths rather than uniform breakage throughout the network.[12–14]

Along a separate line of inquiry, coarse-grained phantom-chain simulations of end-linked star-polymer networks have revealed that rupture stretch $\lambda_b$ is systematically organized by the cycle-rank density $\xi$ across a wide range of branch-point functionality $f$ and reaction conversion $p$.[15–19] Systematic variation of the $\lambda_b(\xi)$ curve has been reported depending on strand density $\rho$ [20] and length $N_s$ [21,22]. To rationalize this $\lambda_b$–$\xi$ scaling, a phenomenological mechanical model has been proposed in which a bottleneck strand is connected in series with an effective elastic medium whose stiffness increases with $\xi$.[23,24] This model yields $\lambda_b - 1 = (\lambda_{bs} - 1)[1 + \nu_h/(1 + c'\xi)]$, where $\lambda_{bs}$, $\nu_h$, and $c'$ represent the breaking stretch of the bottleneck, effective medium compliance, and parallel redundancy of the elastic path. With the physical upper bound $c' = 2$, this form is capable of reproducing the $\lambda_b(\xi)$ curves in various conditions, including networks with bimodal strand length[25]. This series construction motivates a comparison with path-based descriptions. However, the circuit analogy alone does not imply equivalence.

Meanwhile, a largely independent tradition explains network rupture from the extension of individual strands rather than multi-strand paths. Dating back to Kuhn and Grün’s[26] non-Gaussian single-chain statistics and classical affine finite-extensibility arguments[27], this viewpoint treats rupture as an individual load-bearing strand reaching a critical extension. Most recently, Masubuchi and Everaers[28] developed a constrained-fluctuation extreme-value theory within this single-strand framework. The root-mean-square strand extension $w_0$ of the energy-minimized elastic backbone is governed by junction fluctuation suppression and Foster’s electrical-network theorem.[29,30] This theory links the cycle-rank density $\xi$ to $w_0$. It yields the first-scission stretch from extreme-value statistics over the $M_{\mathrm{ls}}$ load-bearing strands as $\lambda_{\mathrm{EV}} = \sqrt{3}\, N_K l_K / \left( w_0 \sqrt{2 \ln M_{\mathrm{ls}}} \right)$. Subsequent stress relaxation is also related to the Foster leverage $\ell_e$ of broken strands. Concerning $\lambda_b(\xi)$, the theory yields $\lambda_b = C_{\mathrm{EV}} \sqrt{(1 + \xi)/\xi}$, and accurately fits several datasets with the single parameter $C_{\mathrm{EV}}$.

Intuitively, the shortest-path picture and the single-strand extension picture appear to describe the same physical mechanism. Both identify the earliest strands pulled taut under deformation as the locus of rupture. In this study, both frameworks are evaluated on nearly 40,000 realizations of athermal phantom star-polymer networks spanning uniform functionality, bimodal functionality mixtures, strand length, density, and system size. The results confirm that the examined networks are consistent with Zhang’s spatial-branching speed law and geometric bound $\lambda_{\mathrm{SP}}$. A considerable number of the first-breaking strands are not included in the shortest path. Nevertheless, the $\lambda_b$–$\xi$ relation based on the shortest-path theory, $\lambda_b = C_{\mathrm{SP}} / \sqrt{\ln(1 + 2\xi)}$, can capture the data to a similar extent as the extreme-value theory. Details are shown below.

## 2. Theory

Below, the strand-scale formulation of Zhang et al.’s spatial-branching shortest-path theory[7] is summarized for star-polymer networks. Consider a reduced multigraph of branch points connected by intact network strands modeled as freely jointed chains of $N_K$ Kuhn segments of length $l_K$, with equilibrium mean-square end-to-end distance $\langle R^2 \rangle = N_K l_K^2$ and contour length at rupture $r_c = N_K l_K$. In a locally tree-like exploration with uncorrelated endpoint degrees, the mean offspring number per step is the branching factor

$$\mu = \frac{\langle z(z - 1) \rangle}{\langle z \rangle}, \qquad (1)$$

where $z$ is the coordination number of a branch point (the number of intact strands connected to the branch point). For uniform $f$-functional stars that react independently to conversion $p$, the mean-field value is $\mu = (f - 1)p$. For mixtures of $f_1$- and $f_2$-functional stars parameterized by the fraction $\phi$ of precursor arms belonging to $f_1$-functional stars, the corresponding mean-field expression is

$$\mu = p[\phi(f_1 - 1) + (1 - \phi)(f_2 - 1)]. \qquad (2)$$

When each step along a strand is an independent three-dimensional Gaussian vector of mean-square length $\langle R^2 \rangle = N_K l_K^2$ with one-dimensional variance $\sigma_x^2 = N_K l_K^2/3$ along the stretch axis $x$, the large-deviation rate function is $I(v) = v^2/(2\sigma_x^2)$. With the number of strands $n$, the average path number $K$ which reaches a distance $X$ longer than $nv$ is written as

$$\langle K \rangle_{X \geq nv} \approx \mu^n P(X \geq nv) \sim \exp[n \ln \mu \, - \, n \, I(v)], \tag{3}$$

where $P(X \geq nv)$ is the tail probability that a single path of n strands exceeds distance $nv$. The condition $\langle K \rangle \geq 1$ gives the asymptotic shortest-path advance speed

$$v_{\mathrm{Z}} = \sqrt{2\sigma_x^2 \ln \mu} = l_K \sqrt{\frac{2}{3} N_K \ln \mu}. \tag{4}$$

If all strands along a shortest path of length $n_{\mathrm{Z}}$ were pulled uniformly taut to the contour length $r_c = N_K l_K$, the path would reach its geometric limit at

$$\lambda_{\mathrm{Z}} \equiv \frac{N_K l_K}{v_{\mathrm{Z}}} = \sqrt{\frac{3N_K}{2 \ln \mu}}. \tag{5}$$

For networks in a periodic boundary condition along $x$ with a periodic distance $L_{x,0}$, the advance speed and geometric uniform-taut bound are given as

$$v_{\mathrm{SP}} = \frac{L_{x,0}|m_x|}{n_{\mathrm{SP}}}, \qquad \lambda_{\mathrm{SP}} = \frac{N_K l_K}{v_{\mathrm{SP}}} = \frac{n_{\mathrm{SP}} \, N_K l_K}{L_{x,0}|m_x|}. \tag{6}$$

Here, $m_x$ is the winding number along $x$ and $n_{\mathrm{SP}}$ is the shortest periodic cycle length. $\lambda_{\mathrm{SP}}$ is a geometric upper bound on the stretch attainable while all strands of that path remain intact. It need not coincide with either first scission or the nominal stress peak. Zhang et al. associated their critical stretch with the onset of extensive bond breaking, rather than a universal prediction for the first individual cut[7]. The present minimum periodic cycle is also distinct from the distribution of shortest paths between prescribed distant node pairs used in that theory.

To relate $\mu$ to the cycle-rank formulation, let $\xi = (E - V)/V$ be the excess-edge count per vertex on a specified graph population, with the finite-component term in the exact cycle rank omitted as in the simulation convention. The mean coordination number is then $\langle z \rangle = 2E/V = 2(1 + \xi)$. Rewriting Eq. (1) in terms of $\langle z \rangle$ and the coordination-number variance $\langle \Delta z^2 \rangle \equiv \langle z^2 \rangle - \langle z \rangle^2$ yields the exact graph identity

$$\mu = \langle z \rangle - 1 + \frac{\langle \Delta z^2 \rangle}{\langle z \rangle} = 1 + 2\xi + \frac{\langle \Delta z^2 \rangle}{2(1 + \xi)}. \tag{7}$$

For a uniform $f$-functional network at complete conversion, $\langle \Delta z^2 \rangle = 0$ and $\mu = 1 + 2\xi$. Equation (7) requires that the coordination moments and the edge and vertex counts refer to the same graph. Equation (1) is an exact degree-moment statistic, but its identification with the exploration growth factor additionally assumes negligible degree correlations and repeated visits. If $\lambda_{\mathrm{SP}} \sim \lambda_b$ and $\langle \Delta z^2 \rangle = 0$ are assumed, Eqs. (5) and (7) yield the following equation for the $\lambda_b$–$\xi$ relation.

$$\lambda_b = C_{\mathrm{SP}} \sqrt{\frac{1}{\ln(1 + 2\xi)}} \qquad (8)$$

where $C_{\mathrm{SP}}$ is a parameter.

Meanwhile, in constrained-fluctuation extreme-value theory[28], first scission is governed not by the straightening of an entire path, but by the single most extended strand among the $M_{\mathrm{ls}}$ load-bearing strands of the elastic backbone. For an isotropic Gaussian distribution of undeformed ground-state strand end-to-end vectors with root-mean-square width $w_0$ deforming affinely under volume-conserving uniaxial stretch, the leading extreme-value criterion gives

$$\lambda_{\mathrm{EV}} = \frac{\sqrt{3}\, N_K l_K}{w_0 \sqrt{2 \ln M_{\mathrm{ls}}}} = \sqrt{\frac{3 N_K}{2 \gamma_{\mathrm{eff}} \ln M_{\mathrm{ls}}}}, \qquad (9)$$

with normalized frozen fraction $\gamma_{\mathrm{eff}} = w_0^2 / (N_K l_K^2)$. Comparing Eqs. (5) and (9), the two descriptions yield the same condition-average stretch scaling if $\gamma_{\mathrm{eff}} \ln M_{\mathrm{ls}} \propto \ln \mu$. Concerning the $\lambda_b$–$\xi$ relation, if $\gamma_{\mathrm{eff}} = \mathrm{c}\xi / (1 + \xi)$ reported earlier [28] and $\lambda_{\mathrm{EV}} \propto \lambda_b$,

$$\lambda_b = C_{\mathrm{EV}} \sqrt{\frac{1 + \xi}{\xi}} \qquad (10)$$

where $C_{\mathrm{EV}}$ is a parameter.

## 3. Simulations and Analysis

The simulation scheme is basically the same as that used in earlier studies[31,32] and is summarized briefly. Star prepolymers with $f$ arms and $N_a$ harmonic beads per arm ($b^2 = 1$) are dispersed in a cubic periodic box and end-linked to conversion $p$, forming network strands of $N_s = 2N_a + 1$ bonds. After quenching to the athermal ground state ($T = 0$) via FIRE-2.0 energy minimization[33,34] , each network is stretched uniaxially along $x$ at constant volume ($\lambda = L_x / L_{x,0}$, $L_y = L_z = L_{x,0} / \sqrt{\lambda}$) by alternating affine increments with energy minimization. A bond ruptures when its squared length exceeds $b_c^2 = 1.5$ ($r_c = b_c N_s$). In terms of the Kuhn parameters introduced in Section 2, each simulation strand corresponds to $N_K = (b_c^2/b^2)N_s = 1.5\,N_s$ segments of Kuhn length $l_K = b^2/b_c = 1/\sqrt{1.5}$, preserving $\langle R^2 \rangle = N_K l_K^2 = N_s b^2$ and $r_c = N_K l_K = b_c N_s$.

Five simulation series comprising nearly 40,000 realizations across 457 conditions are analyzed. The primary uniform series (called P-series hereafter) spans $f = 3$–$8$ and $p = 0.60$–$0.95$ at $N_a = 5$ ($N_s = 11$) and bead density $\rho = 8$. The bimodal mixture series (M-series) combines $f_1 = 3$ and $f_2 = 8$ precursors across arm fractions $\phi = 0.0$–$1.0$ and $p = 0.60$–$0.95$ ($N_s = 11$, $\rho = 8$). Here, $\phi$ denotes the arm fraction of $f_1 = 3$ stars rather than the molecular number fraction and directly obeys Eq. (2), $\mu_{\mathrm{th}} = p(7 - 5\phi)$. The density series (D-series) varies $\rho = 2,4,16,$ and $32$ across $f = 3$–$8$ and $p = 0.60$–$0.95$ ($N_s = 11$). The system-size series (S-series) uses $f = 4$, $p = 0.80$ and $0.95$ ($N_s = 11, \rho = 8$) with the initial star count varying from $M = 210$ to $33{,}600$. Finally, the strand-length series (N-series) varies $N_a = 2$–$32$ ($N_s = 5$–$65$) across $f = 3$–$8$ and $p = 0.60$–$0.95$.

From each undeformed configuration, the reduced multigraph of branch points and intact junction-to-junction strands is constructed (preserving parallel strands and periodic image shifts), and bridges are pruned to isolate the elastic backbone of $M_{\mathrm{ls}}$ load-bearing strands. Following the established convention[35,36], the cycle-rank density is normalized by the total initial star count, $\xi = (E_{\mathrm{giant}} - V_{\mathrm{giant}})/V_{\mathrm{initial}}$. This $\xi$ is not identical to the same-population quantity in Eq. (7). Its numerator refers to the giant component, and its denominator refers to all initial stars. By contrast, the branching factor is evaluated on the pruned backbone. Their approximate correspondence for uniform networks is tested in Fig. 1, rather than imposing it as a graph identity. This distinction becomes important near gelation, where the giant-component fraction and dangling structures cannot be neglected. Shortest periodic cycles with nonzero $x$-winding ($m_x \neq 0$) are obtained by exact breadth-first search on the lifted periodic graph, yielding $n_{\mathrm{SP}}$, $v_{\mathrm{SP}}$, $\lambda_{\mathrm{SP}}$, and the union of all tied shortest cycles of length $n_{\mathrm{SP}}$. For microscopic first-scission tracking, over 7,000 uniquely identified single-first-cut realizations are extracted across all 30 P-series conditions (supplemented by representative conditions from M, D, S, and N-series, excluding realizations with multiple simultaneous bond scissions at the first recorded break step without guessing scission order). In addition, 12 full fracture trajectories track $n_{\mathrm{SP}}$ and stress simultaneously through percolation loss.

Figure 1 summarizes the initial-structure parameter space spanned by these five simulation series before stretching. This figure illustrates how the dataset decouples the control variables in Section 2. In Fig. 1a, the backbone branching factor $\mu_{\mathrm{bb}}$ of uniform networks (P-series, blue circles) closely follows the uniform-network limit of Eq. (7), $\mu = 1 + 2\xi$ (dashed line). By contrast, bimodal functionality mixing in M-series (orange squares) introduces substantial coordination-number variance $\langle \Delta z^2 \rangle$ and shifts $\mu_{\mathrm{bb}}$ systematically upward toward the exact complete-conversion bimodal envelope ($f_1 = 3, f_2 = 8, p = 1$) $\mu = (10\xi - 2)/(1 + \xi)$ (solid curve). Figure 1b directly compares the two dimensionless denominators governing Eqs. (5) and (9), $\ln \mu_{\mathrm{bb}}$ and $\gamma_{\mathrm{eff}} \ln M_{\mathrm{ls}}$. Across uniform fixed-size networks (P and N-series), the two control variables remain nearly collinear along a single proportionality line (dashed line). By contrast, the remaining three series deliberately break this collinearity in distinct directions. S-series (red diamonds) moves horizontally by varying $\ln M_{\mathrm{ls}}$ at fixed $\mu_{\mathrm{bb}}$ and $\gamma_{\mathrm{eff}}$. M-series (orange squares) shifts vertically upward by increasing $\mu_{\mathrm{bb}}$ via $\langle \Delta z^2 \rangle$ at fixed $\gamma_{\mathrm{eff}}$. D-series (green triangles) fans upward as lowering $\rho$ shrinks $w_0$ (reducing $\gamma_{\mathrm{eff}}$). Meanwhile, $\mu_{\mathrm{bb}}$ remains virtually invariant.

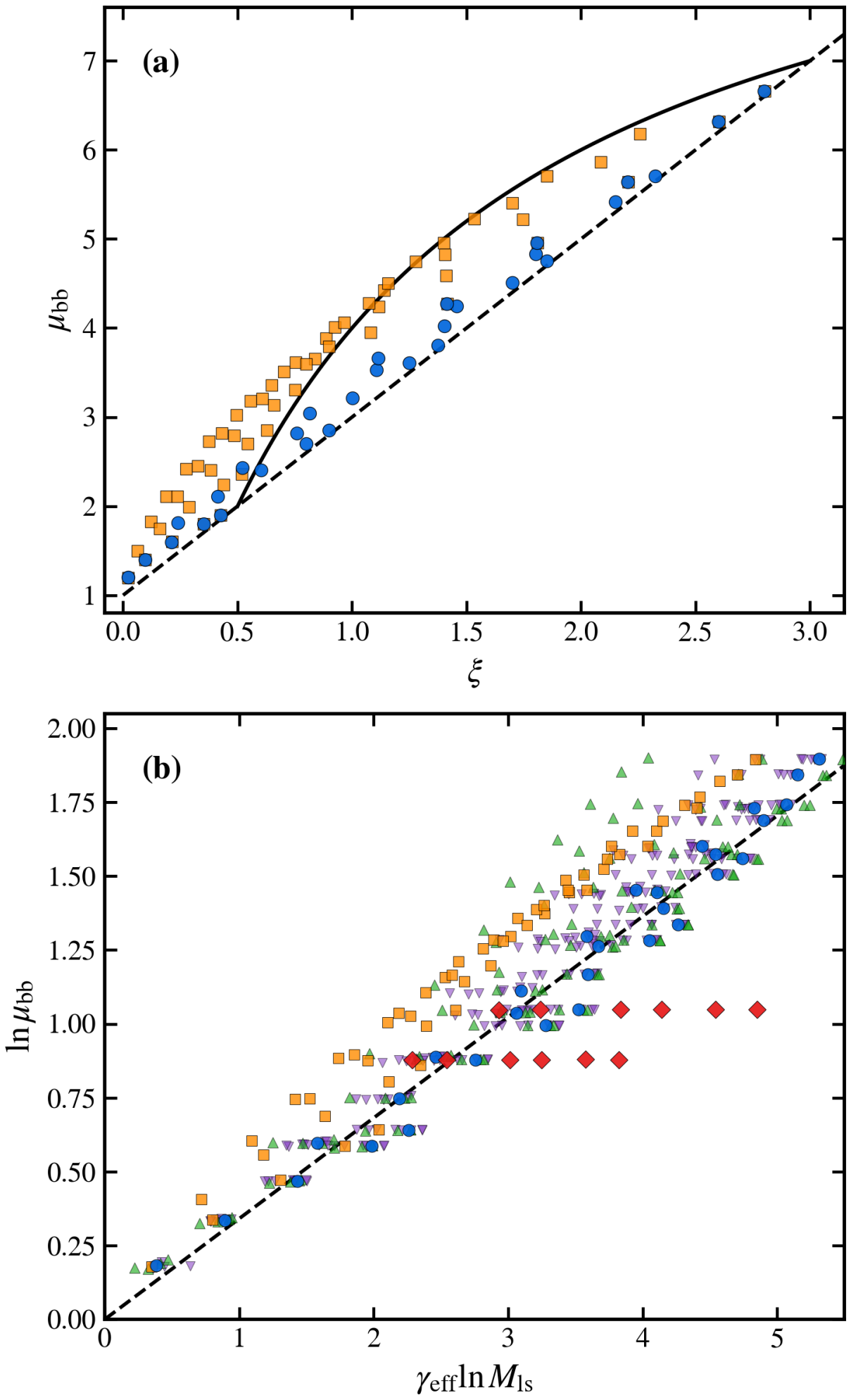

**Figure 1.** Initial-structure parameter space of the undeformed networks prior to stretching. (a) Backbone branching factor $\mu_{\mathrm{bb}}$ versus cycle-rank density $\xi$ for uniform (P-series, blue circles) and bimodal-functionality (M-series, orange squares) networks at $N_s = 11$; the dashed line shows the uniform-network

limit of Eq. (7), $\mu = 1 + 2\xi$ ($\langle \Delta z^2 \rangle = 0$), and the solid curve shows the exact complete-conversion bimodal envelope $\mu = (10\xi - 2)/(1 + \xi)$ ($0.5 \leq \xi \leq 3.0$). (b) Comparison of the dimensionless theoretical control variables $\ln\mu_{\mathrm{bb}}$ and $\gamma_{\mathrm{eff}}\ln M_{\mathrm{ls}}$ across all five simulation series (blue circles: P-series, orange squares: M-series, green triangles: D-series, red diamonds: S-series, purple inverted triangles: N-series); the dashed line indicates linear proportionality fitted to P-series.

## 4. Results and Discussion

Figure 2 illustrates the three-dimensional deformation, stress–strain response, shortest-path evolution, and bond-scission progression of a representative condition (P-series, $f = 4, p = 0.80$). In panel (a), snapshots of a single realization are drawn at the same magnification and aligned above their stretch positions. In (i), a 6-strand shortest periodic cycle (red) spans the undeformed cubic box, and the strand destined to break first (blue) lies off this path. In (ii), just before first scission, the blue strand nearly reaches its rupture contour length. The intact shortest path remains far from taut. In (iii), near the nominal stress peak, multiple strands have ruptured, and the shortest periodic path reroutes to a longer cycle. The currently most-stretched intact strand (blue) again lies off the shortest path. Panels (b) and (c) display the nominal stress $\sigma_n$, broken-strand fraction $\varphi_{\mathrm{bb}}$, and instantaneous shortest-path length $n_{\mathrm{SP}}$ for this realization (bold curves), together with five additional realizations (light gray curves in panel b) illustrating realization-to-realization scatter. Notably, $\varphi_{\mathrm{bb}}$ turns on at $\lambda_{\mathrm{first}}$. However, $n_{\mathrm{SP}}$ remains unchanged until well past first scission. Sequential rerouting then increases $n_{\mathrm{SP}}$ and extends network survival past the initial path bound $\lambda_{\mathrm{SP}}$. Across the 12 fully tracked trajectories spanning uniform and mixed networks, $n_{\mathrm{SP}}$ increases immediately at $\lambda_{\mathrm{first}}$ in only a single case, and stress still continues to rise smoothly. In all other cases, either the first cut lies off the shortest path or alternate tied cycles preserve $n_{\mathrm{SP}}$. Thus, first scission and a change of the minimum cycle length do not mark the stress peak in these trajectories. Even just before $x$-percolation loss, the re-evaluated $\lambda_{\mathrm{SP}}$ remains well above the actual percolation-loss stretch.

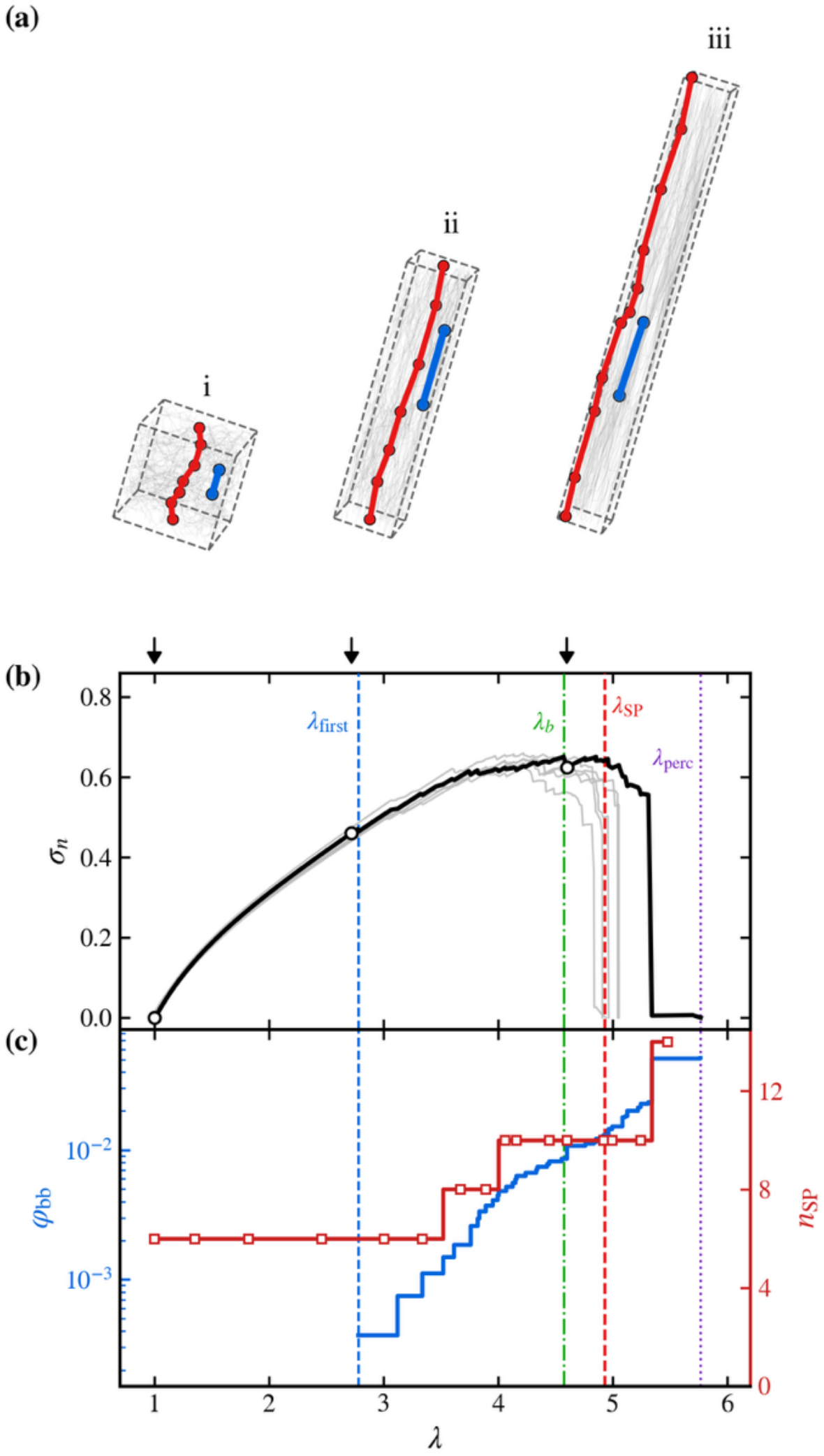

**Figure 2.** Deformation and rupture of phantom networks at $f = 4, p = 0.8$ (P-series). (a) Three-dimensional snapshots of a representative realization drawn at the same magnification and aligned above their stretch positions (downward arrows) at (i) $\lambda = 1$ ($n_{\text{SP}} = 6$), (ii) $\lambda = 2.7$ ($n_{\text{SP}} = 6$), and (iii) $\lambda = 4.6$ ($n_{\text{SP}} = 10$); dashed lines outline the periodic box, light gray segments show the elastic backbone, red bold segments show a shortest periodic cycle, and blue bold segments highlight the first-breaking strand in (i, ii) and the most-stretched intact strand in (iii). (b) Nominal stress $\sigma_n$ versus $\lambda$ for the highlighted realization (bold black curve; open circles mark states i–iii) and five additional realizations at $f = 4, p = 0.8$ (light gray curves). (c) Broken-strand fraction $\varphi_{\text{bb}}$ (left axis, blue) and shortest-path length $n_{\text{SP}}$ (right axis, red step curve with open squares) versus $\lambda$. Vertical lines in (b, c) indicate $\lambda_{\text{first}}$, $\lambda_b$, $\lambda_{\text{SP}}$, and $\lambda_{\text{perc}}$.

Figure 3 quantifies how frequently first bond scission actually occurs on an initial shortest $x$-winding periodic cycle across all 30 conditions in the P-series (over 7,000 uniquely identified single-first-cut realizations). Panel (a) shows $P_{\mathrm{SP},1}$, the fraction of realizations in which the first-breaking strand belongs to a single representative initial shortest cycle of length $n_{\mathrm{SP}}$. As $\xi$ increases from the gel point toward dense networks, $P_{\mathrm{SP},1}$ decreases smoothly from roughly $0.5$ down to $0.1$. The growing number of parallel load-bearing strands makes any individual shortest path increasingly unlikely to contain the first cut.

Multiple periodic cycles can share the exact same minimum length $n_{\mathrm{SP}}$. Therefore, panel (b) shows $P_{\mathrm{SP}}$, the fraction of realizations in which the first-breaking strand belongs to the union of all tied initial shortest cycles. Even under this criterion, roughly half of all first-scission events occur completely off every initial shortest cycle. The non-monotonic rise of $P_{\mathrm{SP}}$ at high $\xi$ and the small sawtooth oscillations near $\xi \approx 1$ reflect the combinatorial proliferation and integer-length ($n_{\mathrm{SP}} \approx 6$) discretization of tied shortest cycles rather than a stronger shortest-path fracture mechanism. The dashed curves in Fig. 3b do not simply connect data points, but show the purely geometric prediction obtained without running rupture simulations. Namely, in the undeformed network, the nonbridge strand predicted to reach $r_c$ first under volume-preserving uniaxial affine stretching is selected and tested to see whether it lies on the initial shortest-cycle union. Across all 30 conditions, this affine single-strand prediction reproduces $P_{\mathrm{SP}}$ almost identically. The enrichment on the shortest-cycle union is therefore compatible with a shared geometric cause. Strands with extreme initial axial extension $|X_i|$ are simultaneously favored as steps of shortest spanning paths. Note that this test concerns the exact minimum-cycle union, and not the larger population of near-minimal paths emphasized by Mohanty et al.[8] Consequently, off-minimum-path scission does not exclude a contribution from the short-length tail of a path distribution.

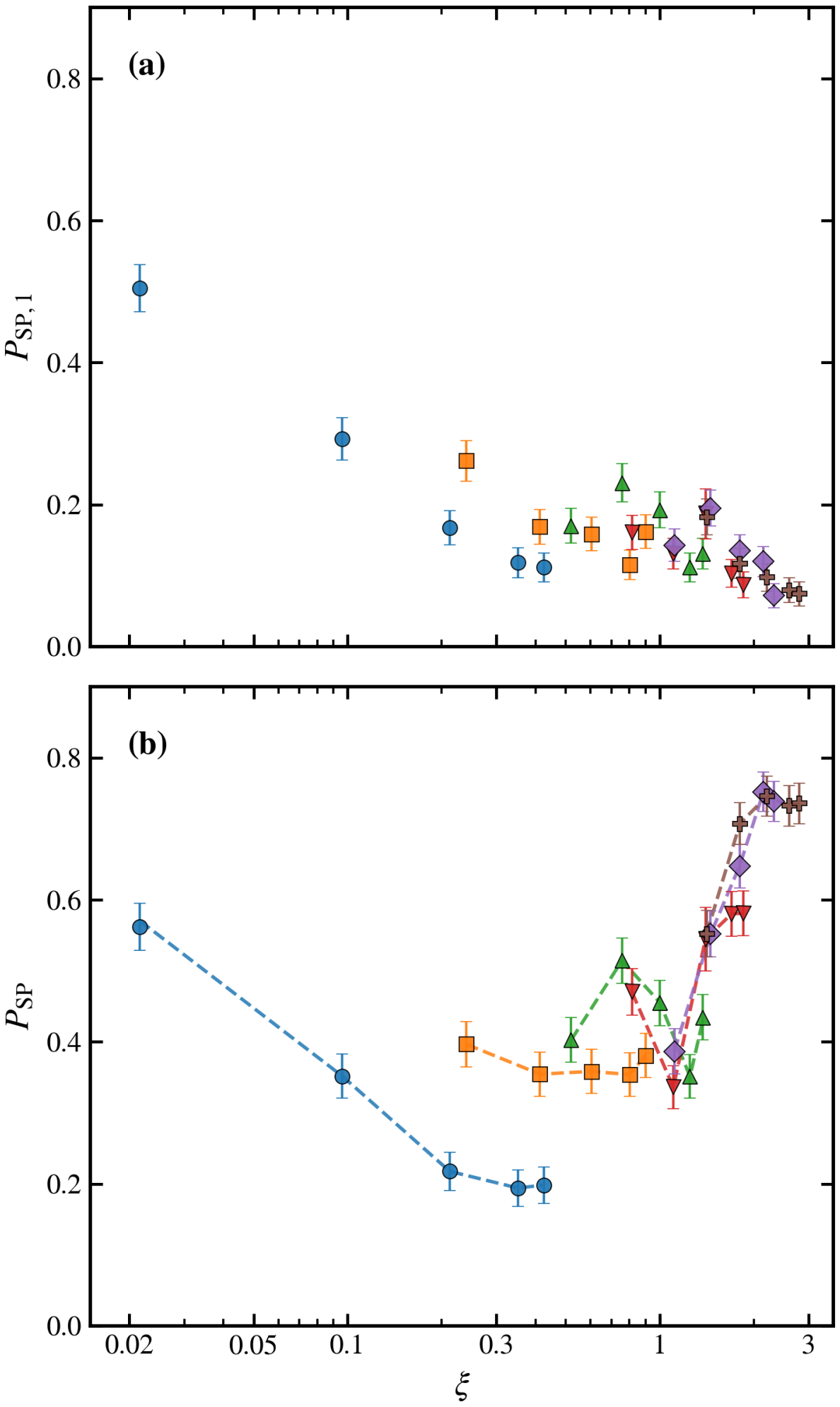

**Figure 3.** Fraction of P-series realizations in which the simulated first-breaking strand belongs to (a) a single representative initial shortest $x$-winding periodic cycle, $P_{\mathrm{SP,1}}$, and (b) the union of all tied initial shortest periodic cycles of length $n_{\mathrm{SP}}$, $P_{\mathrm{SP}}$, plotted against $\xi$ across all 30 conditions (blue circles: $f = 3$, orange squares: $f = 4$, green upward triangles: $f = 5$, red downward triangles: $f = 6$, purple diamonds: $f = 7$, brown pluses: $f = 8$; error bars denote binomial standard errors). In (b), dashed curves show the purely geometric affine single-strand prediction.

To separate structural scaling from the force-law-dependent rupture mechanism, Figure 4 tests Zhang’s spatial-branching speed law, Eq. (4), and geometric bound, Eq. (5), across all five series using only undeformed network geometry without fitting rupture data. In Fig. 4a, $v_{\mathrm{SP}}/\sqrt{N_s}$ collapses linearly against $\sqrt{\ln \mu_{\mathrm{bb}}}$, where $\mu_{\mathrm{bb}}$ is the branching factor for the elastic backbone obtained from the simulated networks according to Eq. (1). The result confirms the theoretical square-root scaling up to a finite-box prefactor ($v_{\mathrm{SP}}/v_{\mathrm{Z}} \approx 0.85$), which is discussed later. Crucially, $v_{\mathrm{SP}}$ is governed by the ideal strand length $\sqrt{N_K}\, l_K$ rather than the quenched ground-state width $w_0$. Namely, replacing $\sqrt{N_K}\, l_K$ with $w_0$ destroys the collapse by more than a factor of three across P-series. Physically, $n_{\mathrm{SP}}$ and $|m_x|$ are fixed by the periodic connectivity established during end-linking, while the box dimension $L_{x,0}$ is held fixed during quenching to $T = 0$. Thus, quenching changes local strand extensions without changing the periodic path scale. Concerning the $N_s$ dependence, Fig. 4b shows that $v_{\mathrm{SP}}$ follows the expected $N_s^{1/2}$ scaling closely, with a slight downward tilt. Larger $N_s$ reduces $n_{\mathrm{SP}}$ in a finite box and strengthens the finite-step reduction below $v_{\mathrm{Z}}$, consistent with the same finite-box prefactor. Figure 4c directly verifies this finite-size effect in S-series. As the box size and $\langle n_{\mathrm{SP}} \rangle$ increase, $v_{\mathrm{SP}}/v_{\mathrm{Z}}$ rises monotonically toward unity, approximately following the illustrative finite-step correction $v_{\mathrm{SP}}/v_{\mathrm{Z}} \simeq 1 - \ln n_{\mathrm{SP}}/(2n_{\mathrm{SP}})$ (solid curve). The prefactor of $0.85$ in Figs. 4a and 4b is quantitatively consistent with $n_{\mathrm{SP}} \approx 6$ in the P-series. Applying this heuristic correction directly to the measured geometric bound, Fig. 4d demonstrates that $\lambda_{\mathrm{SP}}[1 - \ln n_{\mathrm{SP}}/(2n_{\mathrm{SP}})]/N_s^{1/2}$ across all five series collapses onto Zhang’s parameter-free theoretical curve $\lambda_{\mathrm{Z}}/N_s^{1/2} = 3/(2\sqrt{\ln \mu})$ from Eq. (5) using $N_K = 1.5N_s$ (dashed curve). This agreement supports the leading spatial-branching scaling. The logarithmic correction used here is a heuristic description of the finite-step trend, not a derived universal correction for minimum periodic cycles. Zhang et al.[7] distinguish front-position and finite-target first-passage corrections, whose coefficients depend on the branching process and the target geometry. A derivation for the present periodic-cycle search is still required. The corrected collapse should therefore not be interpreted as a parameter-free validation of the finite-size coefficient.

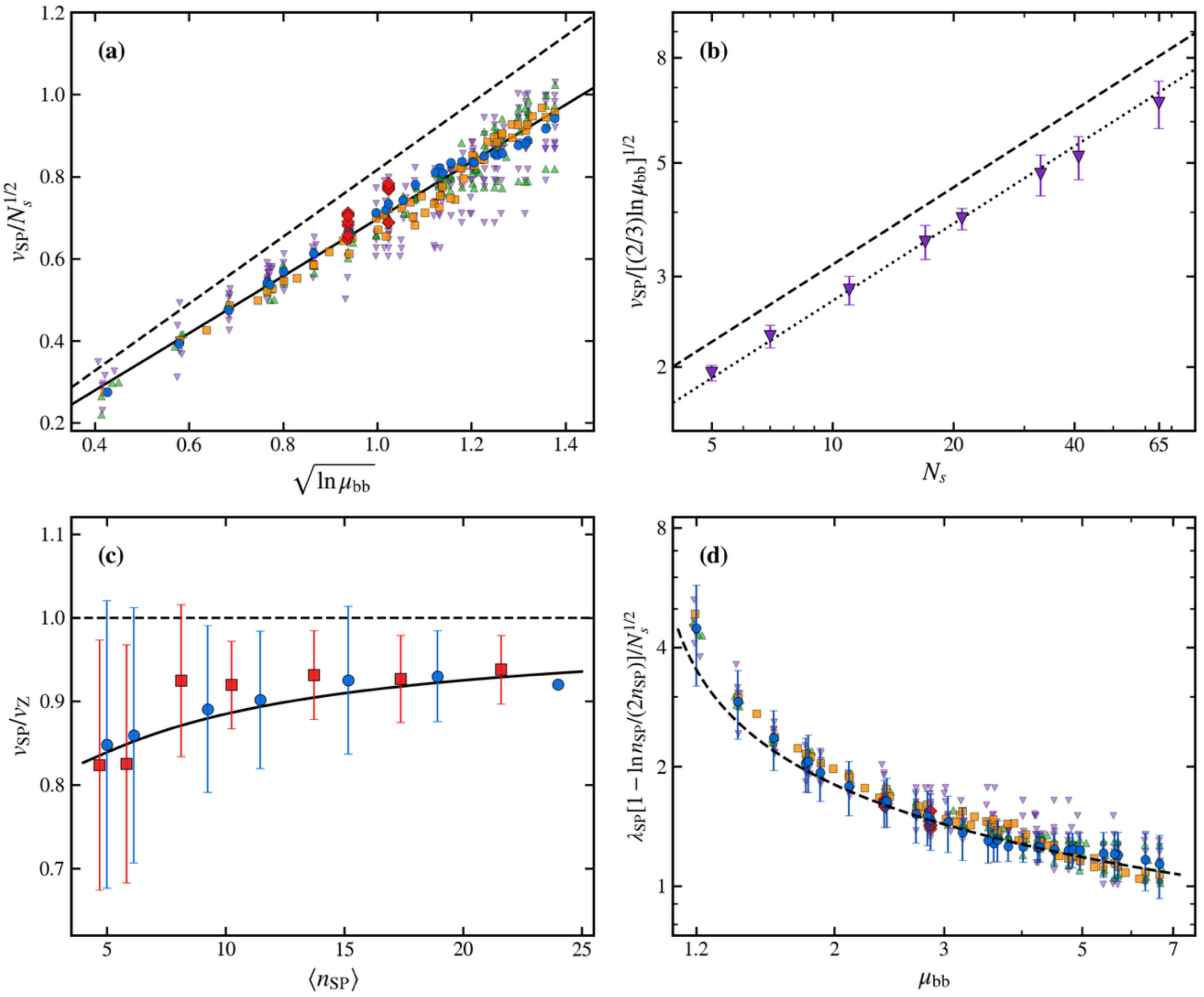

**Figure 4.** Direct structural test of Zhang’s spatial-branching theory for the undeformed networks. (a) $v_{\mathrm{SP}}/\sqrt{N_s}$ versus $\sqrt{\ln \mu_{\mathrm{bb}}}$ across all five series (symbols as in Fig. 1b); dashed line, parameter-free Eq. (4); solid line, proportionality with finite-box prefactor $0.85$. (b) Strand-length scaling in N-series ($N_s = 5$–$65$; mean $\pm$ SD over $f$ and $p$); dashed line, $N_s^{1/2}$; dotted line, $0.85\,N_s^{1/2}$. (c) System-size dependence of $v_{\mathrm{SP}}/v_{\mathrm{Z}}$ versus $\langle n_{\mathrm{SP}} \rangle$ in S-series ($f = 4$; blue circles, $p = 0.80$; red squares, $p = 0.95$; $M = 210$–$33{,}600$; error bars denote realization-to-realization standard deviations); dashed line, asymptotic limit $1.0$; solid curve, heuristic finite-step correction $1 - \ln n_{\mathrm{SP}}/(2n_{\mathrm{SP}})$. (d) Heuristically finite-step-corrected $\lambda_{\mathrm{SP}}[1 - \ln n_{\mathrm{SP}}/(2n_{\mathrm{SP}})]/N_s^{1/2}$ versus $\mu_{\mathrm{bb}}$ across all five series (vertical error bars on P-series denote realization-to-realization standard deviations); dashed curve, parameter-free Zhang prediction $\lambda_{\mathrm{Z}}/N_s^{1/2}$ from Eq. (5). The correction in (c, d) describes the observed trend and its coefficient has not been derived for the present periodic-cycle definition.

Figures 2 and 3 show that first bond scission does not require uniform tautening of the initial shortest periodic paths. Nevertheless, Figure 5 shows that both $\lambda_{\text{first}}$ (Fig. 5a) and $\lambda_b$ (Fig. 5b) exhibit remarkably strong correlations with $\lambda_{\text{SP}}$ across all five series. The data lie well below the uniform-taut limit $\lambda = \lambda_{\text{SP}}$ (gray solid line) along nearly constant proportionality ratios ($\lambda_{\text{first}} \approx 0.5\,\lambda_{\text{SP}}$ and $\lambda_b \approx 0.7\,\lambda_{\text{SP}}$, dashed lines). At first glance, one might attribute this tight correlation to the fact that nearly half of first scissions still occur on the initial shortest-cycle union (Fig. 3b). Figure 5c tests this hypothesis directly by excluding every realization whose first cut lies on any initial shortest periodic cycle and plotting only the strictly off-path realizations across all 30 P-series conditions, comprising approximately 3,600 realizations in total. Both $\lambda_{\text{first}}$ (open blue circles) and $\lambda_b$ (open red triangles) remain close to the same $0.5\,\lambda_{\text{SP}}$ and $0.7\,\lambda_{\text{SP}}$ lines obtained from the full ensemble. Thus, the correlation does not require first scission on an exact initial minimum cycle. It is consistent with an ensemble correlation driven by two shared structural factors. First, both $\lambda_{\text{SP}}$ and $(\lambda_{\text{first}}, \lambda_b)$ carry the same strand-length scale $\sqrt{N_s}$. Second, at fixed system size, increasing network connectivity $\xi$ shortens spanning paths via $\mu \approx 1 + 2\xi$ (Eq. 7). At the same time, it suppresses junction fluctuations via Foster’s theorem ($\gamma_{\text{eff}} = w_0^2/(N_K l_K^2) \approx \xi/(1 + \xi)$) and raises the initial pre-stretch $w_0$ of all backbone strands (including off-path strands). The two quantities $\sqrt{\ln(1 + 2\xi)}$ and $\sqrt{\xi/(1 + \xi)}$ co-vary across the sampled range $\xi \sim 0.1–3$ (Fig. 1b). Networks with larger $w_0$ therefore have smaller $\lambda_{\text{SP}}$. This co-variation produces an apparent correlation even for strictly off-path ruptures. Systematic departures from the dashed lines nevertheless emerge in the three series designed to break this collinearity (S, M, and D-series, see Fig. 1). However, the square-root dependence on $(\ln\mu)^{-1/2}$ and $(\gamma_{\text{eff}} \ln M_{\text{ls}})^{-1/2}$ compresses those shifts on the wide logarithmic scale of Fig. 5.

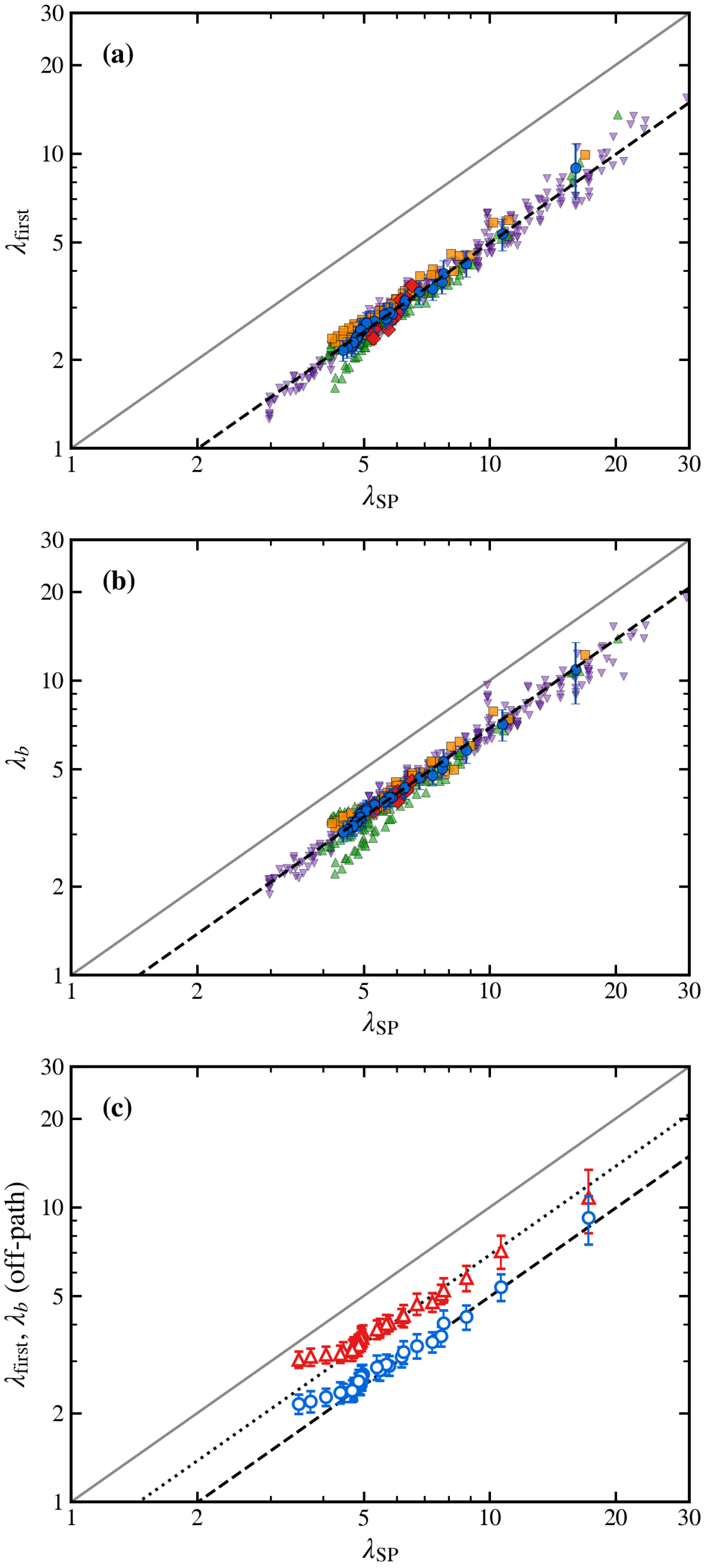

**Figure 5.** Rupture stretches versus the measured shortest-path uniform-taut bound $\lambda_{\text{SP}}$. (a) $\lambda_{\text{first}}$ and (b) $\lambda_b$ across all five simulation series (symbols as in Fig. 1b; vertical error bars on P-series denote realization-to-realization standard deviations); gray solid lines mark $\lambda = \lambda_{\text{SP}}$, and black dashed lines show the P-series median ratios $\lambda_{\text{first}} = 0.5\,\lambda_{\text{SP}}$ in (a) and $\lambda_b = 0.7\,\lambda_{\text{SP}}$ in (b). (c) Condition-averaged $\lambda_{\text{first}}$ (open blue circles) and $\lambda_b$ (open red triangles) evaluated strictly on off-path P-series realizations (zero first cuts on any initial shortest cycle, ca. 3,600 realizations across all 30 conditions; error bars denote standard deviations), compared with the full-ensemble lines $0.5\,\lambda_{\text{SP}}$ (dashed) and $0.7\,\lambda_{\text{SP}}$ (dotted).

Figure 6 isolates the system-size dependence in S-series ($M = 210\text{–}33{,}600$), revealing a fundamental distinction between the extrinsic onset of damage ($\lambda_{\text{first}}$) and the intensive macroscopic stress peak ($\lambda_b$). In Fig. 6a, $\lambda_{\text{SP}}$ (squares) saturates for $M \geq 1{,}680$ (consistent with Fig. 4c), whereas $\lambda_{\text{first}}$ (circles) decreases continuously, following the extreme-value prediction (dotted curves) while $\mu_{\text{bb}}$ and $w_0$ remain virtually invariant. Plotting the ratios against $\lambda_{\text{SP}}$ on a linear scale (Fig. 6b) highlights this divergence cleanly. By contrast, $\lambda_b$ (triangles in Fig. 6a) exhibits almost no system-size dependence, and the ratio $\lambda_b/\lambda_{\text{SP}} \approx 0.7$ remains nearly horizontal across the entire size range (Fig. 6b). Meanwhile, the post-peak survival margin $\lambda_{\text{perc}} - \lambda_b$ decreases with increasing $M$ in the completed trajectories.

The contrasting size dependences of $\lambda_{\text{first}}$ and $\lambda_b$ in Fig. 6 clarify the physical relationship between extreme-value statistics, fiber-bundle theory, and shortest-path scaling. For $\lambda_{\text{first}}$, extreme-value statistics ($\lambda_{\text{EV}} \propto r_c/[w_0\sqrt{\ln M_{\text{ls}}}]$) is essential because first scission is an extrinsic weakest-link event. For macroscopic rupture $\lambda_b$, however, the relative stress change caused by an isolated cut is expected to scale as $O(A_F/M_{\text{ls}})$ when its amplification remains bounded, with the stress amplification factor $A_F = 1 + 1/\xi$ used as a representative mean-field estimate. This argument assumes that the cut does not trigger a system-spanning cascade or localized instability. The observed size-insensitive peak is consistent with collective damage rather than the first isolated cut. Over the simulated range, the weakest-link size dependence of $\lambda_{\text{first}}$ is not observed in $\lambda_b$, and the ratio $C_p = \lambda_{\text{first}}/\lambda_b$ itself decreases with system size. Instead, as demonstrated by the independent-strand affine cutoff baseline according to classical fiber-bundle models[37–39], truncating an isotropic Gaussian strand distribution of width $w_0$ at $|X_0| < r_c/\lambda$ yields a nominal stress

$$\sigma_n^{\text{ind}}(\lambda) \propto \lambda \int_{-r_c/\lambda}^{r_c/\lambda} X_0^2 \, P(X_0) \, dX_0 \propto u^{-1}[\text{erf}(u) - (2/\sqrt{\pi})ue^{-u^2}] \tag{11}$$

with $u = \sqrt{3/2}\, r_c/(w_0\lambda)$, which peaks at $u^* \sim 1.5$ and defines a size-independent baseline

$$\lambda_b^{\text{ind}} = \sqrt{3/2}\, r_c/(u^* w_0) \approx 0.8\, r_c/w_0 \tag{12}$$

The simulated peaks lie below this baseline by an approximately size-independent empirical factor ($\approx 0.77$ at $\rho = 8$), consistent with an additional effect of post-scission relaxation and load redistribution. Consequently, $\lambda_b \propto r_c/w_0$ remains nearly invariant with $M$. Notably, $\lambda_{\text{SP}}$ is also an intensive quantity in the thermodynamic limit. Thus, $\lambda_{\text{SP}}$ actually shares the proper size-invariance of $\lambda_b$, unlike raw $\lambda_{\text{EV}}$. However, the intensive scale supplied by the independent-strand baseline is $r_c/w_0$ rather than $\lambda_{\text{SP}}$.

The distinction between first scission and a collective stress peak is also made in the path-population theory proposed by Sharma[11]. Here, the distinction is tested through system-size variation and individual scission trajectories, and the statistical population is expressed in terms of ground-state strand extensions. The affine-cutoff baseline does not resolve the spatial redistribution after each cut. Its empirical shift must therefore be distinguished from a first-principles prediction of the peak and from the extreme-value prediction of the first cut. Comparisons with model polymer gels such as Tetra-PEG networks[40–42] equipped with mechanophore probes[12–14] could test the distinction between early damage and the stress peak. At fixed $f, p, N_s$, varying preparation concentration $c/c^*$ in the high-overlap regime may affect the peak stretch $\lambda_b$ more strongly than early damage onset, as suggested by the saturation of $\lambda_{\text{first}}$ at the higher simulated densities. Optical onset, however, depends on the detection threshold and observation volume and is not generally the first molecular scission.

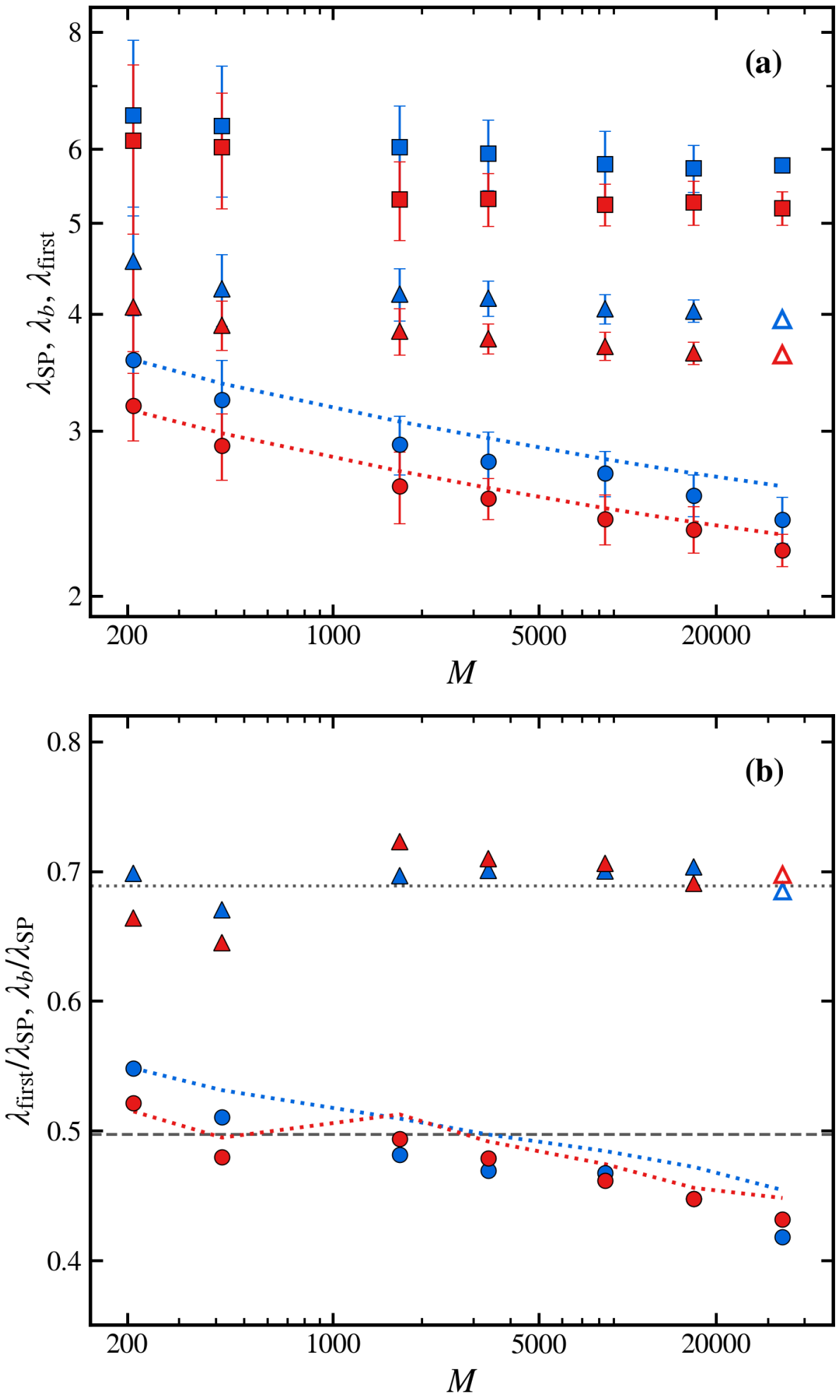

**Figure 6.** System-size dependence in S-series ($f = 4$; blue, $p = 0.80$; red, $p = 0.95$; $M = 210–33{,}600$). (a) Unscaled stretches $\lambda_{\mathrm{SP}}$ (squares), $\lambda_b$ (triangles; open triangles at $M = 33{,}600$ denote partial maxima), $\lambda_{\mathrm{first}}$ (circles), and the finite-sample half-normal extreme-value prediction (dotted curves) versus $M$; error bars denote realization-to-realization standard deviations. (b) Ratios $\lambda_b/\lambda_{\mathrm{SP}}$ (triangles) and $\lambda_{\mathrm{first}}/\lambda_{\mathrm{SP}}$ (circles) versus $M$, compared with the fixed-size P-series median ratios $0.69$ (horizontal dotted line) and $0.50$ (horizontal dashed line) from Fig. 5 and the extreme-value ratio $\lambda_{\mathrm{EV}}/\lambda_{\mathrm{SP}}$ (colored dotted curves).

Figure 7 directly compares the candidate intensive descriptors ($w_0/N_s^{1/2}$, $\mu_{\mathrm{bb}}$, and $\xi$) for the scaled macroscopic rupture stretch $\lambda_b/N_s^{1/2}$ across P, M, S, and N-series (with the D-series examined separately in Fig. 8). Against $w_0/N_s^{1/2}$ (Fig. 7a), the parameter-free independent-strand affine fiber-bundle baseline $\lambda_b^{\mathrm{ind}}/N_s^{1/2} = 0.99/(w_0/N_s^{1/2})$ (red dotted line) sits systematically $\approx 30\%$ above the simulations. Shifting this baseline by an empirical redistribution factor gives ca. $0.76/(w_0/N_s^{1/2})$ (red dashed line) and collapses P, M, and S-series. In Fig. 7a, the N-series (purple inverted triangles) displays a wider band across the red dashed line than in Figs. 7b and 7c. This result is because increasing $N_s$ at fixed bead density simultaneously shifts $w_0/N_s^{1/2}$ rightward by $\approx 10\%$ owing to the finite reaction capture radius, and raises $\lambda_b/N_s^{1/2}$ upward by $\approx 10\%$, as prepolymer overlap increases[28]. These two shifts add constructively perpendicular to the negatively sloped curve in Fig. 7a. Against $\mu_{\mathrm{bb}}$ (Fig. 7b), borrowing the Zhang functional form[7] with one fitted constant ($1.24/\sqrt{\ln \mu_{\mathrm{bb}}}$, black dashed curve) tracks P-series reasonably well. However, it slightly splits M-series (orange squares) above P-series. In M-series, $\langle \Delta z^2 \rangle$ raises $\mu_{\mathrm{bb}}$ without altering $\lambda_b$. For this issue, larger functionality contrasts may provide a more stringent test. Spatial and degree correlations would also need to be considered.

Plotting against $\xi$ (Fig. 7c) brings all three models together on an equal footing. The red dashed curve is from Fig. 7a owing to the previously reported relation[28] $w_0^2/N_s = 0.91\,\xi/(1 + \xi)$. The black dashed curve is from Fig. 7b according to the uniform-network mapping by Eq. (7) ($\mu = 1 + 2\xi$). Without refitting on $\xi$, both dashed curves yield similar predictions across $\xi \gtrsim 0.5$, in good agreement with the P-series in this $\xi$ range. In contrast, both curves overestimate the near-gel data ($\xi < 0.1$). The two-parameter mechanical series model[24] with its physical upper bound $c' = 2$ (black solid curve) captures the $\xi \gtrsim 0.1$ master curve. However, it rolls over below the data at the lowest-$\xi$ point ($\xi \approx 0.02$).

This result clarifies why both frameworks can describe $\lambda_b(\xi)$ semi-phenomenologically with a single fitting constant in uniform networks at fixed density, even though neither directly derives $\lambda_b$ from first principles. Within the constrained-fluctuation framework, $\lambda_b$ is anchored to the size-independent fiber-bundle baseline $\lambda_b^{\mathrm{ind}}$, whereas the post-scission load-redistribution factor $\lambda_b/\lambda_b^{\mathrm{ind}}$ depends only weakly on $\xi$. A single constant $C_{\mathrm{EV}}$ represents this empirical shift. Concerning the shortest-path framework, $1/\sqrt{\ln(1+2\xi)}$ closely tracks $\sqrt{(1+\xi)/\xi}$ across $\xi \sim 0.2–3$. Once a single empirical constant $C_{\mathrm{SP}}$ absorbs the overall downward shift ( $\lambda_b \approx 0.7\,\lambda_{\mathrm{SP}}$ ), $C_{\mathrm{SP}}/\sqrt{\ln(1+2\xi)}$ therefore serves as a proxy for $C_{\mathrm{EV}}\sqrt{(1+\xi)/\xi}$.

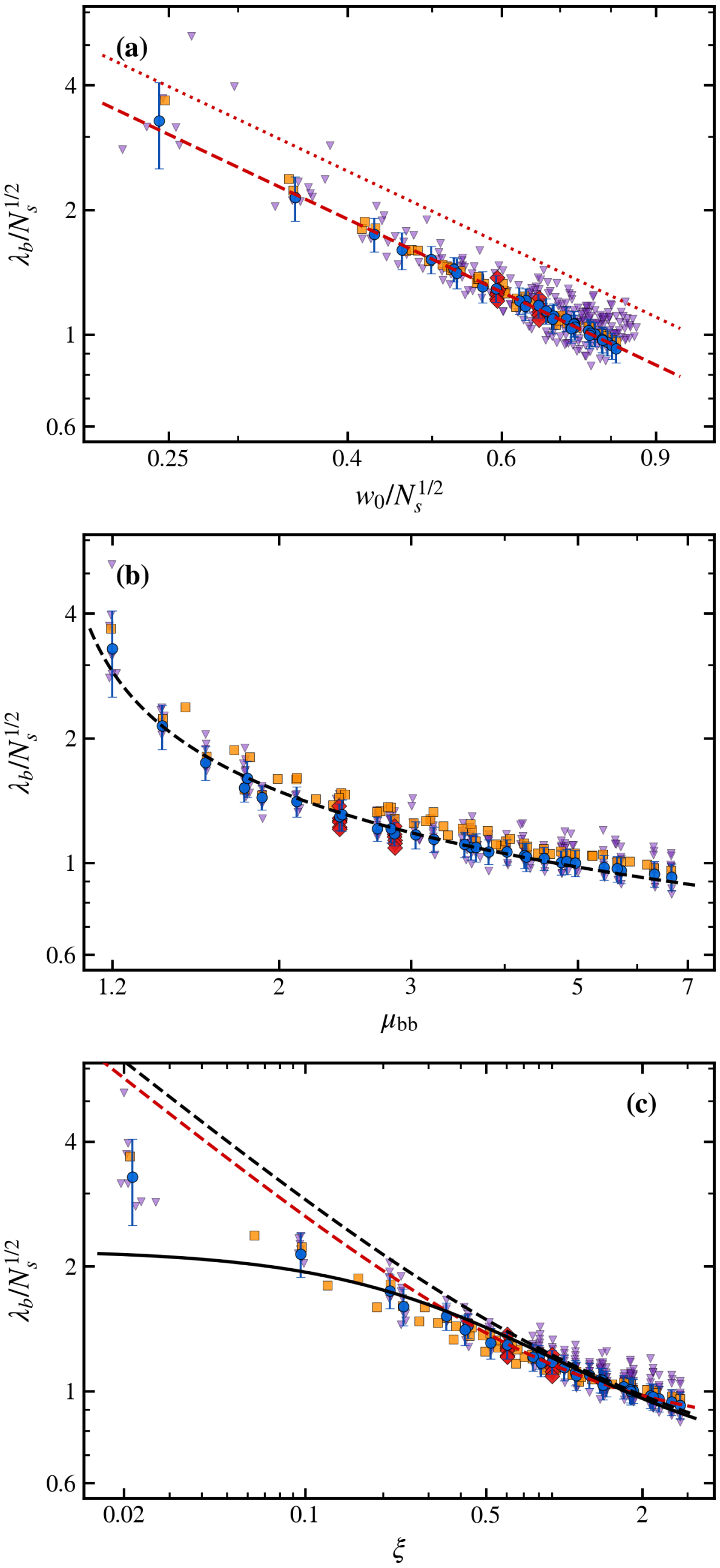

**Figure 7.** Scaled stress-peak stretch $\lambda_b/N_s^{1/2}$ across P, M, S, and N-series (symbols as in Fig. 1b; vertical error bars on P-series denote realization-to-realization standard deviations). (a) Versus $w_0/N_s^{1/2}$: red dotted line, parameter-free independent-strand affine fiber-bundle limit $0.99/(w_0/N_s^{1/2})$; red dashed line, empirically shifted one-parameter curve $0.76/(w_0/N_s^{1/2})$. (b) Versus $\mu_{\mathrm{bb}}$: black dashed curve, one-parameter Zhang functional-form fit $1.24/\sqrt{\ln \mu_{\mathrm{bb}}}$. (c) Versus $\xi$: red dashed curve, $w_0$-based prediction $0.76/\sqrt{0.91\,\xi/(1+\xi)}$ from (a) without refitting on $\xi$; black dashed curve, shortest-path prediction $1.24/\sqrt{\ln(1+2\xi)}$ from (b) using the approximate uniform-network mapping Eq. (7) without refitting on $\xi$; black solid curve, two-parameter mechanical series model fit to P-series with $c' = 2$.

Figure 8 isolates D-series ($\rho = 2,4,8,16,$ and $32$ at $N_s = 11$), testing the transferability of the fixed-density reductions. At high connectivity ($\xi \gtrsim 0.5$), $\lambda_b$ fans out substantially with density, whereas near the gel point ($\xi \lesssim 0.1$), all five densities converge toward a common plateau. Neither the constrained-fluctuation curve (red dashed) nor the shortest-path curve (black dashed) from Fig. 7c can describe this behavior. Because their single prefactors are fixed on the P-series ($\rho = 8$), they match only that reference density at high $\xi$ and diverge above the data for $\xi < 0.2$. The measured descriptor changes do not explain this fan within the present reductions. Since the branching factor $\mu_{\mathrm{bb}}$ is invariant with $\rho$, the shortest-path proxy has no mechanism for the density fan. In the constrained-fluctuation framework, $w_0$ increases with $\rho$ and already saturates together with $\lambda_{\mathrm{first}}$ by $\rho = 8$, where the undeformed strand distribution enters the Gaussian high-overlap regime. Through $r_c/w_0$ alone, the smaller $w_0$ at low $\rho$ would shift $\lambda_b$ in the opposite direction. Instead, the observed monotonic rise of $\lambda_b$ across the full range $\rho = 2$–$32$ reflects changes in non-Gaussian tails at low $\rho$, as shown earlier[28]. As density increases, the suppression of extreme non-Gaussian strand tails and more uniform post-scission load sharing raise the collective stress peak, which cannot be described by the representative Foster estimate $A_F = 1 + 1/\xi$.

By contrast, the mechanical series model[24] $\lambda_b - 1 = (\lambda_{bs} - 1)[1 + \nu_h/(1 + c'\xi)]$ with its physical upper bound $c' = 2$ (colored solid curves in Fig. 8, two-parameter fits per density) reproduces the density fan across $\xi \gtrsim 0.1$ cleanly. It rolls over slightly below the nearest-gel point at $\xi \approx 0.02$. The high-$\xi$ asymptote $\lambda_{bs}$ (which increases monotonically with increasing $\rho$) can be interpreted as an effective bottleneck failure stretch in a stiff medium. Its density dependence may combine changes in local extension statistics and post-scission load sharing. Meanwhile, the low-$\xi$ rollover $1 + (\lambda_{bs} - 1)(1 + \nu_h)$ remains nearly invariant with $\rho$. The parameter $\nu_h$ represents effective medium compliance and inhomogeneity. Its microscopic relation to the network and cascade dynamics remains to be established.

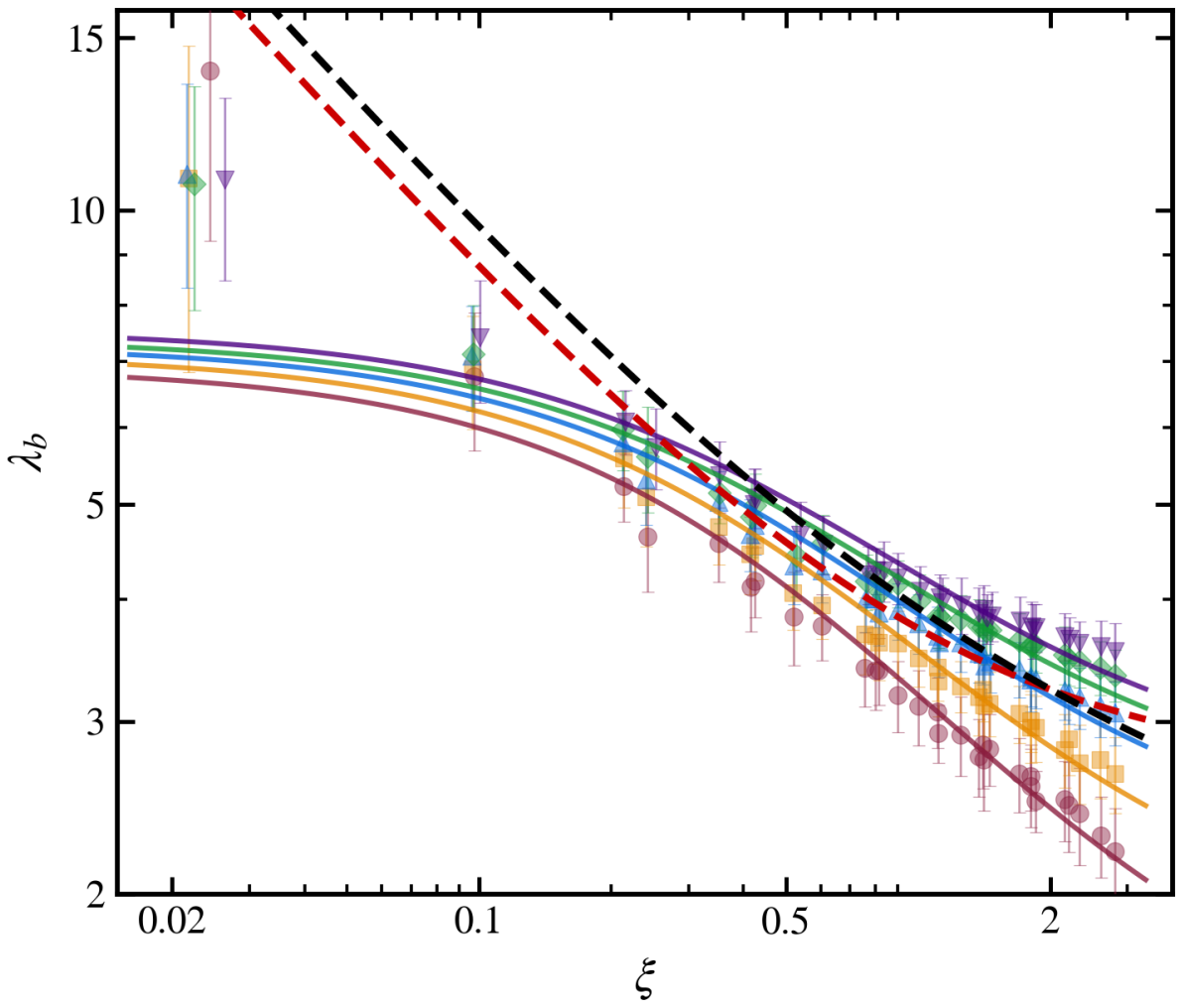

**Figure 8.** Stress-peak stretch $\lambda_b$ versus cycle-rank density $\xi$ for D-series at $N_s = 11$: $\rho = 2$ (burgundy circles), 4 (orange squares), 8 (P-series, blue upward triangles), 16 (green diamonds), and 32 (indigo downward triangles), with realization-to-realization standard deviations. Colored solid curves show two-parameter fits of the mechanical series model $\lambda_b - 1 = (\lambda_{bs} - 1)[1 + \nu_h/(1 + c'\xi)]$ with its physical upper bound $c' = 2$. For comparison, the red dashed curve and black dashed curve show the constrained-fluctuation ($w_0$) and shortest-path ($\mu = 1 + 2\xi$) reference curves from Fig. 7c multiplied by $N_s^{1/2}$ (with their single prefactors fixed at $\rho = 8$).

Figure 9 compares the theoretical curves with literature experimental and simulation datasets. In each panel, the shortest-path and constrained-fluctuation expressions are fitted with a single prefactor. The mechanical series expression is fitted with two parameters (with $c' = 2$ fixed). For the star-PEG gels (Fig. 9a), the mean rupture stretch rises as tri-arm precursors replace tetra-arm precursors at fixed polymer concentration. All three expressions underestimate the increase. One apparent reason is that the plotted $\xi = 1 - s/2$ assumes complete conversion, with $s$ being the mole fraction of tri-arm precursors. Although the actual conversion is not given, it must be less than unity, and the plots shift toward low $\xi$, in which the theoretical curves become steeper. Other possible reasons are that strand length changes with composition, and that reversible strain-induced crystallization occurs in the tri-arm gels[43]. Figure 9b shows the adhesive simulations, including nonbonded interactions and solid interfaces, in which both cohesive and interfacial failure occur. The cycle rank density is estimated by $\xi = f_{av}/2 - 1$ with $f_{av}$ being the mean linker functionality, assuming complete conversion. In this plot, the mechanical series expression describes the tensile stress-peak data more closely than the other two single-coefficient expressions. In the collagen data (Fig. 9c), the maximum principal stretch is defined as $\lambda = \sqrt{\left(1 + {\gamma_p}^2/4\right)} + \gamma_p/2$ with $\gamma_p$ being the peak shear strain, and $\xi = z/2 - 1$ uses the rheologically inferred coordination $z$. The principal stretch changes more steeply with the estimated $\xi$ than the mechanical expression. By contrast, both single-coefficient expressions describe the measured trend. Across these systems, all theoretical curves qualitatively capture the trend, but their limited accuracy does not allow discrimination among rupture mechanisms.

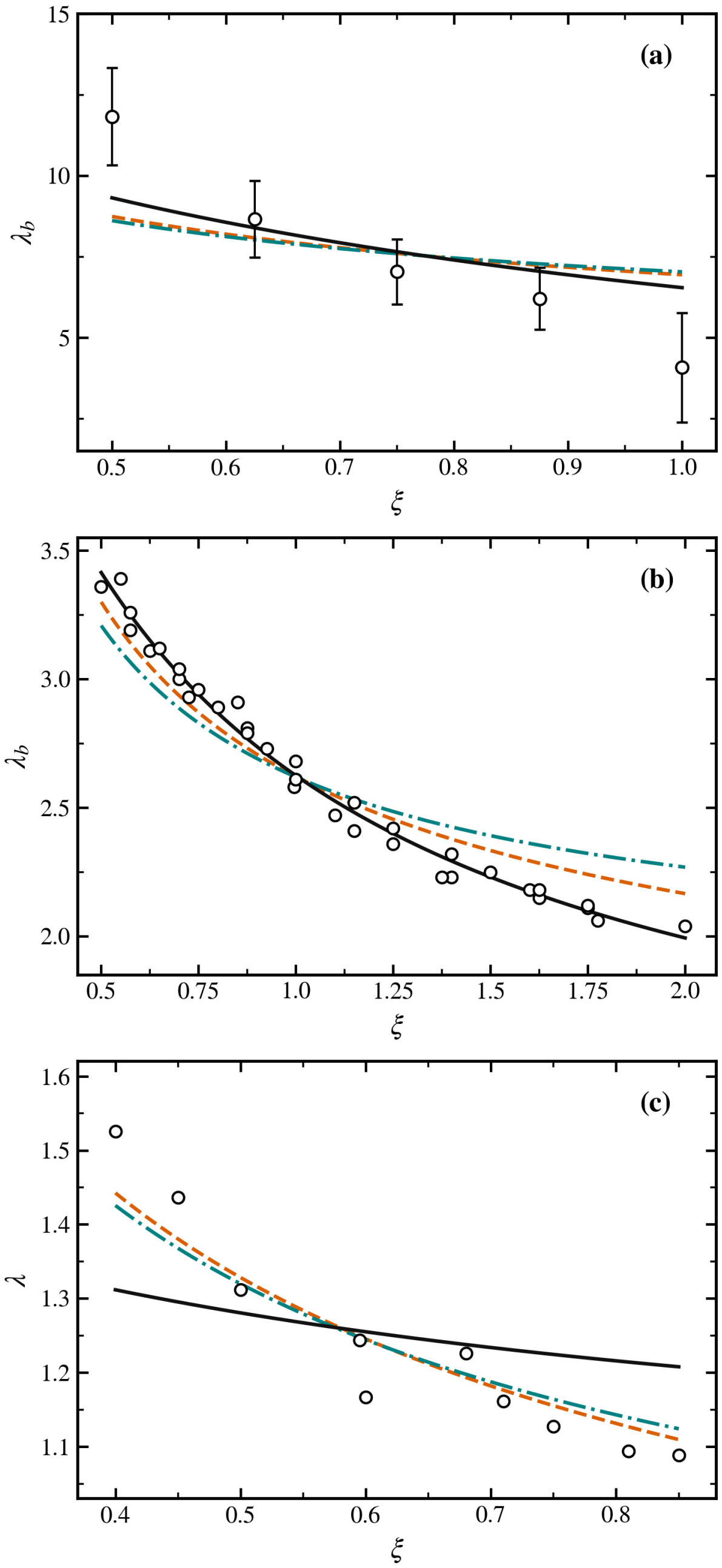

**Figure 9.** Stretch versus connectivity in three literature datasets (experimental and simulation). (a) Fujiyabu et al.[43]: tensile rupture stretch for tri-/tetra-arm PEG gels. Symbols and bars denote means and standard deviations. (b) Tsige et al.[44]: tensile stretch at the stress maximum for bead-spring adhesive network simulations. (c) Burla et al.[45]: maximum principal stretch at the shear stress peak for collagen gels. Curves are shortest-path (orange dashed), constrained-fluctuation (teal dash-dotted), and mechanical series (black solid).

## 5. Conclusions

Zhang’s spatial-branching shortest-path theory and Masubuchi–Everaers’ constrained-fluctuation extreme-value theory have been compared across nearly 40,000 athermal phantom star-polymer networks spanning five systematic parameter series. The measured shortest periodic path velocity $v_{\mathrm{SP}}$ and geometric bound $\lambda_{\mathrm{SP}}$ are consistent with the leading spatial-branching scaling based on the formation-state ideal strand size $\sqrt{N_K}\, l_K$. However, the simulations revealed that uniform tautening of the initial shortest periodic paths is not required for first strand scission in these networks. Four observations support this conclusion. First, rupture initiates well below the critical stretch of the shortest path $\lambda_{\mathrm{SP}}$. Second, the deterministic 3D affine single-strand criterion reproduces the apparent enrichment of first cuts on initial shortest cycles almost identically. Third, realizations whose first cut lies outside the exact shortest-cycle union still retain the correlation with $\lambda_{\mathrm{SP}}$. Fourth, $\lambda_{\mathrm{first}}$ decreases continuously with system size $M$ following $\lambda_{\mathrm{EV}}$. By contrast, $\lambda_{\mathrm{SP}}$ saturates.

Apart from the rupture mechanism, for the intensive macroscopic stress peak $\lambda_b(\xi)$ of uniform networks at a given density, the shortest-path theory combined with $\mu \approx 1 + 2\xi$ derives a single-parameter form $\lambda_b(\xi) = C_{\mathrm{SP}}/\sqrt{\ln(1 + 2\xi)}$. This expression yields comparable accuracy to the constrained-fluctuation model $\lambda_b(\xi) = C_{\mathrm{EV}}\sqrt{(1 + \xi)/\xi}$ to the simulation data obtained for Gaussian networks. The density dependence of $\lambda_b$ is not captured by these one-coefficient expressions, due to non-Gaussian extension statistics and different elastic-path rearrangement after each strand scission.

The $\lambda_b(\xi)$ equations are qualitatively consistent with experimental and simulation results reported earlier. However, the present mechanistic conclusions are derived for the harmonic, athermal, monodisperse-strand networks. Other effects significant in real systems must be considered separately. For instance, in networks with strongly bidisperse arm lengths, two stress peaks and load transfer between strand populations have been reported. A contour-length-weighted shortest-path analysis would be a useful test in that setting. Comparisons across constitutive laws are needed to determine when structural shortest-path correlations correspond to collective path straightening and when local extension statistics suffice. On top of such issues related to network structure, the unnotched nominal-stress peak considered here must be distinguished from fracture energy measured in a notched specimen. The link to such macroscopic rupture remains open. Studies in such directions are ongoing, and the results will be reported elsewhere.

## Acknowledgments

This study was partly supported by the Eno Science Foundation and JSPS KAKENHI (26H02291).

## References

(1) Lake, G. J.; Thomas, A. G. The Strength of Highly Elastic Materials. *Proc. R. Soc. Lond. A Math. Phys. Sci.* **1967**, *300* (1460), 108–119. https://doi.org/10.1098/rspa.1967.0160

(2) Creton, C. 50th Anniversary Perspective: Networks and Gels: Soft but Dynamic and Tough. *Macromolecules* **2017**, *50* (21), 8297–8316. https://doi.org/10.1021/acs.macromol.7b01698

(3) Lin, S.; Ni, J.; Zheng, D.; Zhao, X. Fracture and Fatigue of Ideal Polymer Networks. *Extreme Mech. Lett.* **2021**, *48*, 101399. https://doi.org/10.1016/j.eml.2021.101399

(4) Barney, C. W.; Ye, Z.; Sacligil, I.; McLeod, K. R.; Zhang, H.; Tew, G. N.; Riggleman, R. A.; Crosby, A. J. Fracture of Model End-Linked Networks. *Proceedings of the National Academy of Sciences* **2022**, *119* (7), e2112389119. https://doi.org/10.1073/pnas.2112389119

(5) Stevens, M. J. Interfacial Fracture between Highly Cross-Linked Polymer Networks and a Solid Surface: Effect of Interfacial Bond Density. *Macromolecules* **2001**, *34* (8), 2710–2718. https://doi.org/10.1021/ma000553u

(6) Stevens, M. J. Manipulating Connectivity to Control Fracture in Network Polymer Adhesives. *Macromolecules* **2001**, *34* (5), 1411–1415. https://doi.org/10.1021/ma0009505

(7) Zhang, Z.; Mohanty, S.; Blanchet, J.; Cai, W. Modeling Shortest Paths in Polymeric Networks Using Spatial Branching Processes. *J. Mech. Phys. Solids* **2024**, *187*, 105636. https://doi.org/10.1016/j.jmps.2024.105636

(8) Mohanty, S.; Blanchet, J.; Suo, Z.; Cai, W. Why Is the Strength of an Elastomeric Polymer Network So Low. *NPJ Comput. Mater.* **2026**, *12*, 269. https://doi.org/10.1038/s41524-026-02143-5

(9) Yu, Z.; Jackson, N. E. Shortest Paths Govern Bond Rupture in Thermoset Networks. *Macromolecules* **2025**, *58* (3), 1728–1736. https://doi.org/10.1021/acs.macromol.4c02438

(10) Li, J.; Zhang, K.; Tian, F.; Lei, X.; Shi, X.; Wang, J. Inherent Tensile Strength and Stretchability of Unentangled Elastomers. *Macromolecules* **2025**, *58* (20), 11445–11464. https://doi.org/10.1021/acs.macromol.5c01466

(11) Sharma, P. Intrinsic Strength of Elastomeric Networks. *Phys. Rev. E* **2026**. https://doi.org/10.1103/sk17-8bgv

(12) Ducrot, E.; Chen, Y.; Bulters, M.; Sijbesma, R. P.; Creton, C. Toughening Elastomers with Sacrificial Bonds and Watching Them Break. *Science (1979).* **2014**, *344* (6180), 186–189. https://doi.org/10.1126/science.1248494

(13) Slootman, J.; Waltz, V.; Yeh, C. J.; Baumann, C.; Göstl, R.; Comtet, J.; Creton, C. Quantifying Rate- and Temperature-Dependent Molecular Damage in Elastomer Fracture. *Phys. Rev. X* **2020**, *10* (4), 041045. https://doi.org/10.1103/PhysRevX.10.041045

(14) Wang, S.; Beech, H. K.; Bowser, B. H.; Kouznetsova, T. B.; Olsen, B. D.; Rubinstein, M.; Craig, S. L. Mechanism Dictates Mechanics: A Molecular Substituent Effect in the Macroscopic Fracture of a Covalent Polymer Network. *J. Am. Chem. Soc.* **2021**, *143* (10), 3714–3718. https://doi.org/10.1021/jacs.1c00265

(15) Masubuchi, Y.; Doi, Y.; Ishida, T.; Sakumichi, N.; Sakai, T.; Mayumi, K.; Satoh, K.; Uneyama, T. Phantom-Chain Simulations for the Effect of Node Functionality on the Fracture of Star-Polymer Networks. *Macromolecules* **2023**, *56* (23), 9359–9367. https://doi.org/10.1021/acs.macromol.3c01291

(16) Masubuchi, Y. Phantom Chain Simulations for Fracture of End-Linking Networks. *Polymer (Guildf).* **2024**, *297*, 126880. https://doi.org/10.1016/j.polymer.2024.126880

(17) Masubuchi, Y. Phantom Chain Simulations for Fracture of Polymer Networks Created from Star Polymer Mixtures of Different Functionalities. *Polym. J.* **2024**, *56* (3), 163–171. https://doi.org/10.1038/s41428-023-00862-w

(18) Masubuchi, Y.; Koide, Y.; Ishida, T.; Uneyama, T. Brownian Simulations for Fracture of Star Polymer Phantom Networks. *Polym. J.* **2025**, *57* (4), 483–489. https://doi.org/10.1038/s41428-024-00992-9

(19) Masubuchi, Y.; Ishida, T.; Uneyama, T. Statistics of Rupture in Phantom Chain Network Simulations. *Nihon Reoroji Gakkaishi (Journal of the Society of Rheology, Japan)* **2026**, *54* (4), 213–218. https://doi.org/10.1678/rheology.54.213

(20) Masubuchi, Y.; Ishida, T.; Koide, Y.; Uneyama, T. Phantom Chain Simulations for the Fracture of Star Polymer Networks with Various Strand Densities. *Soft Matter* **2024**, *20* (36), 7103–7110. https://doi.org/10.1039/D4SM00726C

(21) Masubuchi, Y. Phantom Chain Simulations for the Fracture of Star Polymer Networks on the Effect of Arm Molecular Weight. *Macromolecules* **2025**, *58* (12), 6399–6405. https://doi.org/10.1021/acs.macromol.5c00475

(22) Masubuchi, Y.; Ishida, T.; Koide, Y.; Uneyama, T. Influence of Stretching Boundary Conditions on Fracture in Phantom Star Polymer Networks: From Volume to Cross-Sectional Area Conservation. *Polymer (Guildf).* **2025**, *340*, 129280. https://doi.org/10.1016/j.polymer.2025.129280

(23) Masubuchi, Y. A Toy Model for the Cycle Rank Dependence of Stretch at Break in Phantom Chain Network Simulations. *J. Nonnewton. Fluid Mech.* **2026**, *349*, 105620. https://doi.org/10.1016/j.jnnfm.2026.105620

(24) Masubuchi, Y.; Ishida, T.; Uneyama, T. A Generalized Mechanical Model for the Cycle Rank Dependence of Stretch at Break in Phantom Chain Star Polymer Networks. *Polymer (Guildf).* **2026**, *366*, 130896. https://doi.org/10.1016/j.polymer.2026.130896

(25) Masubuchi, Y. Stress Peaks and Rupture in Star-Polymer Networks with Bidisperse Arm Lengths. **2026**. http://arxiv.org/abs/2611.17648

(26) Kuhn, W.; Grün, F. Beziehungen Zwischen Elastischen Konstanten Und Dehnungsdoppelbrechung Hochelastischer Stoffe. *Kolloid-Zeitschrift* **1942**, *101* (3), 248–271. https://doi.org/10.1007/BF01793684

(27) Rubinstein, M.; Panyukov, S. Elasticity of Polymer Networks. *Macromolecules* **2002**, *35* (17), 6670–6686. https://doi.org/10.1021/ma0203849

(28) Masubuchi, Y.; Everaers, R. Stretch at Rupture of Phantom Networks Described by Constrained Fluctuation. **2026**. http://arxiv.org/abs/2612.40100

(29) Foster, R. M. The Average Impedance of an Electrical Network. In *Contributions to Applied Mechanics*; Edwards Bros: Ann Arbor, 1949; pp 333–340.

(30) Tetali, P. Random Walks and the Effective Resistance of Networks. *J. Theor. Probab.* **1991**, *4* (1), 101–109. https://doi.org/10.1007/BF01046996

(31) Masubuchi, Y.; Ishida, T.; Koide, Y.; Uneyama, T. A Review on Molecular Simulations for the Rupture of Cross-Linked Polymer Networks. *Sci. Technol. Adv. Mater.* **2025**, *26* (1), 2587391. https://doi.org/10.1080/14686996.2025.2587391

(32) Masubuchi, Y.; Doi, Y.; Ishida, T.; Sakumichi, N.; Sakai, T.; Mayumi, K.; Uneyama, T. Phantom Chain Simulations for the Fracture of Energy-Minimized Tetra- and Tri-Branched Networks. *Macromolecules* **2023**, *56* (5), 2217–2223. https://doi.org/10.1021/acs.macromol.3c00047

(33) Guénolé, J.; Nöhring, W. G.; Vaid, A.; Houllé, F.; Xie, Z.; Prakash, A.; Bitzek, E. Assessment and Optimization of the Fast Inertial Relaxation Engine (FIRE) for Energy Minimization in Atomistic Simulations and Its Implementation in LAMMPS. *Comput. Mater. Sci.* **2020**, *175*, 109584. https://doi.org/10.1016/j.commatsci.2020.109584

(34) Bitzek, E.; Koskinen, P.; Gähler, F.; Moseler, M.; Gumbsch, P. Structural Relaxation Made Simple. *Phys. Rev. Lett.* **2006**, *97* (17), 170201. https://doi.org/10.1103/PhysRevLett.97.170201

(35) Macosko, C. W.; Miller, D. R. A New Derivation of Average Molecular Weights of Nonlinear Polymers. *Macromolecules* **1976**, *9* (2), 199–206. https://doi.org/10.1021/ma60050a003

(36) Miller, D. R.; Macosko, C. W. A New Derivation of Post Gel Properties of Network Polymers. *Macromolecules* **1976**, *9* (2), 206–211. https://doi.org/10.1021/ma60050a004

(37) Daniels, H. E. The Statistical Theory of the Strength of Bundles of Threads. I. *Proc. R. Soc. Lond. A Math. Phys. Sci.* **1945**, *183* (995), 405–435. https://doi.org/10.1098/rspa.1945.0011

(38) Pradhan, S.; Hansen, A.; Chakrabarti, B. K. Failure Processes in Elastic Fiber Bundles. *Rev. Mod. Phys.* **2010**, *82* (1), 499–555. https://doi.org/10.1103/RevModPhys.82.499

(39) Alava, M. J.; Nukala, P. K. V. V.; Zapperi, S. Statistical Models of Fracture. *Adv. Phys.* **2006**, *55* (3–4), 349–476. https://doi.org/10.1080/00018730300741518

(40) Sakai, T.; Matsunaga, T.; Yamamoto, Y.; Ito, C.; Yoshida, R.; Suzuki, S.; Sasaki, N.; Shibayama, M.; Chung, U. Design and Fabrication of a High-Strength Hydrogel with Ideally Homogeneous Network Structure from Tetrahedron-like Macromonomers. *Macromolecules* **2008**, *41* (14), 5379–5384. https://doi.org/10.1021/ma800476x

(41) Akagi, Y.; Katashima, T.; Sakurai, H.; Chung, U. Il; Sakai, T. Ultimate Elongation of Polymer Gels with Controlled Network Structure. *RSC Adv.* **2013**, *3* (32), 13251–13258. https://doi.org/10.1039/c3ra41580e

(42) Akagi, Y.; Sakurai, H.; Gong, J. P.; Chung, U.; Sakai, T. Fracture Energy of Polymer Gels with Controlled Network Structures. *J. Chem. Phys.* **2013**, *139* (14), 144905. https://doi.org/10.1063/1.4823834

(43) Fujiyabu, T.; Sakumichi, N.; Katashima, T.; Liu, C.; Mayumi, K.; Chung, U.; Sakai, T. Tri-Branched Gels: Rubbery Materials with the Lowest Branching Factor Approach the Ideal Elastic Limit. *Sci. Adv.* **2022**, *8* (14), abk0010_1-abk0010_10. https://doi.org/10.1126/sciadv.abk0010

(44) Tsige, M.; Lorenz, C. D.; Stevens, M. J. Role of Network Connectivity on the Mechanical Properties of Highly Cross-Linked Polymers. *Macromolecules* **2004**, *37* (22), 8466–8472. https://doi.org/10.1021/ma049074b

(45) Burla, F.; Dussi, S.; Martinez-Torres, C.; Tauber, J.; van der Gucht, J.; Koenderink, G. H. Connectivity and Plasticity Determine Collagen Network Fracture. *Proceedings of the National Academy of Sciences* **2020**, *117* (15), 8326–8334. https://doi.org/10.1073/pnas.1920062117